\documentclass[11pt,reqno,oneside]{amsart}
\usepackage[letterpaper,textwidth=6.12in,textheight=9.19in,centering,headsep=14pt]{geometry}
\usepackage[T1]{fontenc}
\usepackage{lmodern,mathtools,amssymb,microtype,tikz}
\definecolor{sea}{HTML}{365961}
\definecolor{rust}{HTML}{8C4829}
\usepackage[hidelinks,pdfauthor={ALLVERSE Team},pdftitle={Mixed derivatives of the low-temperature pressure of the three-dimensional Ising model}]{hyperref}
\allowdisplaybreaks[1]
\newtheorem{theorem}{Theorem}
\newtheorem{lemma}[theorem]{Lemma}
\newtheorem{prop}[theorem]{Proposition}
\newtheorem{cor}[theorem]{Corollary}
\newcommand{\C}{\mathbb C}
\newcommand{\Z}{\mathbb Z}
\newcommand{\N}{\mathbb N}
\newcommand{\dd}{\partial}

\newcommand{\e}{\mathrm e}

\title[three-dimensional Ising model]{Mixed derivatives of the low-temperature pressure of the three-dimensional Ising model}
\keywords{Ising model, low-temperature expansion, differential algebra, lattice polygons}
\date{}
\author{ALLVERSE Team}
\makeatletter
\renewcommand{\@setauthors}{%
  \par\medskip
  {\centering\normalsize\bfseries\authors\par
   \smallskip\normalfont\small Tongji University, Shanghai, 200092, P. R. China\par}%
  \medskip}
\makeatother
\thanks{\raggedright\textit{ALLVERSE Team Members:} Hang Lin (\texttt{2411378@tongji.edu.cn}), Qi Huang (\texttt{2511391@tongji.edu.cn}), Chongwen Liu(\texttt{tongjiliuchongwen@icloud.com}), Yongwei Pan (\texttt{exianerslm@gmail.com}), Jia-Jie Qin (\texttt{qin\_jiajie@tongji.edu.cn}), Jiangsheng Wang (\texttt{jiangsheng\_wang@126.com}), Wanyou Xu(\texttt{2632723@tongji.edu.cn}), Gang Yan (\texttt{gyan@tongji.edu.cn})}

\begin{document}
\begin{abstract}
In the simple cubic Ising model, how does spin alignment between layers change as we strengthen the bonds within each layer? At zero field this response is the covariance per site of the two bond sums. We prove that at low temperature it satisfies no polynomial identity with coefficients rational in the two means per site, the couplings and the Boltzmann weights. Yet the two means serve as local analytic coordinates in part of this regime. The underlying result is algebraic independence of the reduced pressure and all its mixed derivatives as formal series over the rational function field in two or three independent weights. The proof uses droplets that lie in a single layer. A differential equation would force their counts to satisfy a linear recurrence with polynomial coefficients. Their generating function rules this out. For two weights a finite-volume estimate connects the formal result to equilibrium fluctuations.
\end{abstract}
\maketitle
\section{Introduction}
Consider the simple cubic Ising model as a stack of square layers at zero magnetic field. Strengthen the bonds within each layer while keeping the bonds between layers fixed. How does the alignment of spins in neighboring layers change?

Let $K_x$ be the dimensionless coupling between layers and $K_\perp$ the coupling in both directions within a layer. Write $\mathcal P$ for the pressure per site. Its derivatives $u_x=\partial_{K_x}\mathcal P$ and $u_\perp=\partial_{K_\perp}\mathcal P$ give the mean sums of spin products per site for the two sets of bonds. The response we seek is
\[
 \chi_{x\perp}=\partial_{K_\perp}u_x
             =\partial_{K_x}\partial_{K_\perp}\mathcal P .
\]
It measures the covariance per site of the two bond sums.

If we know $u_x$ as a function of both couplings, we can simply differentiate it. A different question is whether one polynomial equation relates $\chi_{x\perp}$ to the two means throughout a low-temperature region. We prove that no such equation exists, even with coefficients rational in the couplings and the Boltzmann weights. This distinction matters because the two means can serve as local analytic coordinates in part of this region (Section~8).

\subsection*{From a response function to a question about the pressure}
Set
\[
 Q=\e^{-4K_x},\qquad V=\e^{-4K_\perp},\qquad
 \theta=Q\dd_Q,\qquad \delta=V\dd_V .
\]
Subtracting the contribution of the aligned state gives the reduced pressure $F=\mathcal P-K_x-2K_\perp$. Its low-temperature expansion is $F=\sum_{n\ge2}A_n(Q)V^n$. The response $\chi_{x\perp}=16\theta\delta F$ involves both variables. The distinction between one derivative direction and two is essential.

Li, Li, Qi and Sun \cite[Theorems 2.1 and 3.1]{li} proved algebraic independence of the mixed derivatives at high temperature. At low temperature they ruled out algebraic differential equations in $V$ alone, with $Q$ as a parameter. Their proof uses the highest power of $Q$ at each order $n$. Its degree is $d_n=\lfloor n^2/4\rfloor$ and its coefficient $c_n$ is 1 for even $n$ and 2 for odd $n$.

Allowing $\dd_Q$ changes the question. On a monomial $Q^mV^n$, the operator $\delta$ reads only $n$, whereas $\theta$ reads $m$. At the largest degree these two indices already satisfy a polynomial relation. As observed in \cite[Appendix B.3]{li}, the series $F_0=\sum_{n\ge2} c_n Q^{d_n}V^n$ has the same leading terms, yet
\begin{equation}
 (4\theta-\delta^2)(4\theta-\delta^2+1)F_0=0 .
 \label{eq:counter}
\end{equation}
Indeed, $4d_n-n^2$ is either 0 or $-1$. Thus the leading coefficients cannot decide the mixed derivative question posed in \cite[Section 5.2]{li}. We answer it by retaining a growing number of coefficients at each order.

\begin{theorem}\label{thm:main}
For either choice $G=F$ or $G=\exp F$, the family
\[
 \bigl\{\dd_Q^i\dd_V^j G:\ i,j\in\N_0\bigr\}
\]
is algebraically independent over $\C(Q,V)$ in the fraction field of $\C[Q][[V]]$.
\end{theorem}

Here $\N_0=\{0,1,\ldots\}$. No nonzero polynomial in any finite subfamily vanishes. The theorem applies separately to the two families, which are related by the chain rule (Section~\ref{sec:joint}). Theorem~\ref{thm:three} gives the corresponding result for three independent couplings. For two couplings, Corollary~\ref{cor:responses} transfers the result to thermodynamic responses.

\subsection*{What the leading term misses}
At even order $2k$, move $j$ steps below the leading term. On $Q^{k^2-j}V^{2k}$ the operator $4\theta-\delta^2$ now takes the value $-4j$. Varying $j$ breaks the constraint on the leading terms. We prove that
\[
 [Q^{k^2-j}]A_{2k}(Q)=h_j\qquad(0\le j<k).
\]
For a planar polygon of fixed perimeter, how many shapes have a given area? This question arises in the study of lattice vesicles \cite{ves,po}. Meissner et al.\ \cite{meissner} observed the product pattern in the square-lattice partition function per site in a field. Luo and Tian \cite[Eqs.~(33)--(34), (45)]{lt} proved the stable coefficient formula for that model, including its persistence under exponentiation. Their two indices measure area and half-perimeter.

Why does this planar count occur in three dimensions at zero field? A droplet in one layer breaks two interlayer bonds per flipped spin. Its area therefore plays the role of the field exponent in the planar model. We prove that a deficit $j<k$ forces the droplet into one layer (Theorem~\ref{thm:band}). The planar description persists beyond the range of the counting formula. For $k\ge3$ the formula fails at $j=k$, whereas the cubic and planar pressures first differ at $j=2k-2$ (Appendix~\ref{sec:comparison}).

Our second step is to use $j$ as an independent index. At fixed deficit, a single factor in a product must carry almost all the transverse order. This turns a possibly nonlinear differential equation into a linear recurrence with polynomial coefficients for the counts $h_j$ (Proposition~\ref{prop:force}). Their generating function has a natural boundary, which excludes such a recurrence.

\subsection*{Relation to earlier tests of solvability}
The Ising chain \cite{ising} and the square lattice at zero field \cite{kw,ons} are classical examples of exact solvability. The square-lattice partition function admits both spinor and combinatorial treatments \cite{kauf,kac}. For background and criteria for proposed solutions see \cite{mcc,vis}.

Anisotropic expansions retain information that is lost when the couplings are set equal. Hansel et al.\ \cite{hansel} studied the cubic model using high-temperature expansions and inversion relations. Guttmann and Enting \cite{ge} and Guttmann \cite{gut} used singularities of coefficient functions to test solvability. Rechnitzer developed this method for anisotropic generating functions \cite{rech,rech2}. Tu \cite{tu} used cyclotomic singularities to rule out multivariate D-finiteness of the zero-field high-temperature pressure. D-finiteness concerns a finite-dimensional span of derivatives \cite{lip}. We also allow nonlinear polynomial relations among the derivatives. For background on differential transcendence see \cite{rub}. Guttmann et al.\ \cite{sus} asked a related question for the square-lattice susceptibility.

The choice of variables matters. Li et al.\ \cite[Theorems 6.1 and 6.6]{arith} obtained a pressure series that converges for every real magnetic field. When the temperature parameter $y\in(0,1)$ is transcendental, they also proved differential transcendence in the field variable. We keep the field at zero and vary the bond strengths.

At low temperature, Luo and Tian \cite{lt0,lt} used the growth of droplets to exclude algebraic ordinary differential equations at fixed nonzero field. Their result for coupled layers \cite[Corollary~5]{lt} also assumes a nonzero field and varies one temperature parameter. Here the field vanishes. Both couplings vary independently. A test based only on the leading degree misses the cancellation in \eqref{eq:counter}.

\section{From spins to coefficients}
Let $B$ be a rectangular box in $\Z^3$. Fix the spins outside $B$ to $+1$. A configuration is specified by the set $S\subset B$ of minus spins. Count each nearest-neighbor bond meeting the box once, including bonds to the exterior. Write $p,q,r$ for half the numbers of unlike bonds along $x,z,y$, respectively.

In units of thermal energy the Hamiltonian is
\[
 \mathcal H_B(\sigma)=-K_x\!\!\sum_{\langle u,v\rangle\parallel x}\sigma_u\sigma_v
 -K_\perp\!\!\sum_{\langle u,v\rangle\parallel y,z}\sigma_u\sigma_v .
\]
On each line parallel to an axis, the minus spins form runs. A run breaks two bonds and each broken bond costs $2K_i$ in the dimensionless energy. Thus $p,q,r$ count runs, and division by the weight of the all-plus state gives
\begin{equation}
 \Xi_B(Q,V)=\sum_{S\subseteq B}Q^{p(S)}V^{q(S)+r(S)}, \qquad
 F=\lim_{N\to\infty}N^{-3}\log\Xi_{[1,N]^3}.
 \label{eq:pressure}
\end{equation}
The finite sum is \cite[Eq.~(E.2)]{arith} with $t=1$ and $(y_1,y_2,y_3)=(Q,V,V)$. Every nonempty set contributes at least two transverse runs. Hence $\Xi_B=1+O(V^2)$, the formal logarithm exists, and $A_0=A_1=0$. We take the limit coefficientwise.

\begin{lemma}[Finite differences]\label{lem:box}
Put $a_n(l_1,l_2,l_3)=[V^n]\log\Xi_B$ for a box with the indicated side lengths. Let $\Delta_i$ be the forward difference in $l_i$. For every $m\ge \max(0,n-2)$ the limit in \eqref{eq:pressure} exists at order $n$, and
\begin{equation}
 A_n(Q)=(\Delta_1\Delta_2\Delta_3 a_n)(m,m,m).
 \label{eq:boxes}
\end{equation}
A box with a zero side has partition sum 1.
\end{lemma}

\begin{proof}
Choose any one axis. Number its layers $0,\ldots,L+1$. Delete the first layer, the last layer, or both, to obtain $B^-,B^+$ and $B^\circ$. We claim that
\begin{equation}
 \Xi_B\Xi_{B^\circ}=\Xi_{B^-}\Xi_{B^+}\pmod {V^{n+1}}
 \qquad (n\le L+2).
 \label{eq:exchange}
\end{equation}
Consider a pair $S,T$ on the left, extended by plus spins. At least one of $y,z$ is parallel to the layers. Each occupied layer contributes at least one run in that direction. For each nonempty configuration the other transverse direction contributes at least one more run. Thus at total transverse order at most $n$, the pair occupies at most $n-1$ layers unless both sets are empty. The same bound holds for pairs on the right.

There is a layer empty in both configurations. Choose the first such layer and exchange the parts of $S$ and $T$ strictly below it. At the bottom the first set inherits the empty boundary of $T$, and at the top the second set retains its empty boundary. This also holds if the empty layer is an end layer. The union stays fixed. For a pair on the right the same cut and exchange put the second set inside $B^\circ$, giving the inverse. Since the spins on the cut are all plus, the total number of broken bonds in each direction is unchanged. This proves \eqref{eq:exchange}.

Since each factor has constant term one, the congruence passes to formal logarithms. Translation invariance of box weights gives $\Delta_i^2a_n=0$ whenever $l_i\ge\max(0,n-2)$. Hence $a_n$ is separately affine in the three side lengths beyond this threshold. Iterating the one-variable formula $f(l)=f(m)+(l-m)\Delta f(m)$ in the three coordinates gives a multiaffine polynomial. Its coefficient of $l_1l_2l_3$ is the right side of \eqref{eq:boxes}. Division by $N^3$ on the diagonal and passage to the limit give the claim.
\end{proof}

Earlier low-temperature calculations grouped configurations by energy \cite{sy,sy2}. Algebraic and finite-lattice methods also recover bulk coefficients from finite systems \cite{ent,at}. For long cubic series see \cite{bha,ge2}. Here we keep the dependence on $Q$ at every order in $V$. The coefficient of $V^2$ illustrates the normalization. Each nonempty plane perpendicular to $x$ costs at least two runs. At total order two we must have one plane, one row and one column. The only configuration is a single minus spin, so $A_2(Q)=Q$. At higher orders, configurations near the largest longitudinal degree are still forced to be planar. We show this next.

\section{Why nearly maximal droplets are flat}

Fix the two transverse run counts $q,r$. How large can $p$ be? A filled $q$ by $r$ rectangle in a single plane perpendicular to $x$ has $p=qr$. We first show that any configuration close to this value has to lie in one such plane. No connectivity assumption is needed.

\begin{lemma}[One plane]\label{lem:flat}
Every finite set of minus spins satisfies
\[
 p\le |S|\le qr\le (q+r)^2/4 .
\]
If $qr-p<\min(q,r)$, the set occupies one plane perpendicular to $x$.
\end{lemma}

\begin{proof}
A longitudinal run contains at least one site. In a plane perpendicular to $x$, let $a,b$ be the two transverse run counts. Taking rows parallel to $z$ and columns parallel to $y$, the numbers of occupied rows and columns are at most $a,b$, so the area is at most $ab$. If the occupied planes have counts $(a_i,b_i)$, then
\[
 |S|\le\sum_i a_i b_i\le\Big(\sum_i a_i\Big)\Big(\sum_i b_i\Big)=qr .
\]
A line parallel to either transverse axis stays in its plane. Thus these sums count every run once, even when a line contains several disconnected intervals.

If at least two planes are occupied, separate one from the rest. Denote its counts by $a,b$ and the sums for the rest by $c,d$. These are positive integers. Therefore
\[
 qr-|S|\ \ge\ (a+c)(b+d)-ab-cd=ad+bc
 \ \ge\ a+b+c+d-2=q+r-2 .
\]
Indeed, $ad\ge a+d-1$ and $bc\ge b+c-1$ by positivity. Since $q,r\ge2$, we get $qr-p\ge q+r-2\ge\min(q,r)$, a contradiction.
\end{proof}

\begin{lemma}[Four corners]\label{lem:corners}
Suppose $p=qr-u$ with $0\le u<\min(q,r)$. Up to translation, configurations with counts $(p,q,r)$ are in bijection with ordered quadruples of integer partitions of total size $u$. Reflections and rotations are not identified.
\end{lemma}

\begin{proof}
By Lemma~\ref{lem:flat} the shape is planar and $p=|S|$. If there were fewer than $q$ occupied rows or fewer than $r$ occupied columns, the area loss would be at least $\min(q,r)$. Thus each occupied row and column consists of one run. There are fewer missing sites than rows or columns in the product of the projections. Hence a full row and a full column exist. Their continuity shows that the projections are intervals.

Work inside the resulting $q$-row, $r$-column rectangle. A missing site lies to one side of the full column and above or below the full row. Starting there, move away from the full column along the row. Every site encountered is missing. Now move away from the full row along each of these columns. This gives an empty rectangle reaching a corner. If a missing site reached two corners on opposite horizontal sides, its entire column would be missing. For opposite vertical sides the same argument empties its row. Any two distinct corners differ in at least one of these ways. Thus the assigned corner is unique, independently of the choice of full row and column. At each corner the missing sites thus form a Ferrers diagram, a set of left-justified rows of nonincreasing lengths in coordinates measured from that corner.

Conversely, remove four such diagrams from the corners. Their combined size is smaller than either side length. For corners on opposite horizontal sides the sum of the two diagram heights is at most $u<q$, the number of rows. For opposite vertical sides the sum of the widths is at most $u<r$. Hence the four diagrams are disjoint. In any row, deleted cells are prefixes or suffixes, and fewer than the row length are deleted. The same holds for columns. Each row and column retains one nonempty interval. Reading the missing sites back recovers the four diagrams.
\end{proof}

Let $b_u$ count these quadruples. Choosing how many parts of each size occur at each corner gives
\begin{equation}
 \sum_{u\ge0} b_u z^u=\prod_{m\ge1}(1-z^m)^{-4}.
 \label{eq:parts}
\end{equation}

\section{A stable band of coefficients}

\begin{theorem}[Stable band]\label{thm:band}
For every $k\ge1$ and $0\le j<k$,
\begin{equation}
 [V^{2k}Q^{k^2-j}]F=[V^{2k}Q^{k^2-j}]\exp F=h_j ,
 \qquad
 H(z):=\sum_{j\ge0}h_jz^j
 =\frac{\displaystyle\sum_{d\in\Z} z^{d^2}}{\displaystyle\prod_{m\ge1}(1-z^m)^4}.
 \label{eq:band}
\end{equation}
Both series have $Q$-degree at most $n^2/4$ at order $V^n$.
\end{theorem}

\begin{proof}
Lemma~\ref{lem:flat} gives the degree bound for $\Xi_B$. Products preserve the bound because $\sum n_i^2\le(\sum n_i)^2$. It passes to the logarithm, to the limit and to the exponential.

At order $2k$, let one factor have order $a$ and the remaining factors have total order $2k-a$, with $1\le a\le 2k-1$. By convexity the degree of their product is at most
\[
 \frac{a^2+(2k-a)^2}{4}\le \frac{(2k-1)^2+1}{4}=k^2-k+\tfrac12<k^2-j .
\]
Consequently only the linear term in $\log(1+(\Xi_B-1))$ can contribute. The same reasoning applies to $\exp F$. This is why the finite-volume count survives unchanged in the reduced pressure per site.

Set $p=k^2-j$ and write $q=k+d$, $r=k-d$. The area deficit is $u=qr-p=j-d^2$. Only $d^2\le j$ can occur. Then $u<k-|d|=\min(q,r)$ since $d^2\ge |d|$. By Lemma~\ref{lem:corners}, for fixed $d$ the exact count in a cube of side $N$ is
\[
 N(N+1-q)_+(N+1-r)_+\, b_{j-d^2},
 \qquad x_+=\max(x,0).
\]
The prefactor counts the plane and the translations of the bounding rectangle. Dividing by $N^3$ and taking the limit gives $h_j=\sum_{d^2\le j}b_{j-d^2}$. Equation~\eqref{eq:parts} gives \eqref{eq:band}.
\end{proof}

\begin{figure}[htbp]\centering
\begin{tikzpicture}[x=.36cm,y=.36cm]
\foreach \xx/\w/\h/\name in {0/5/5/{Square},10/5/5/{Four choices},20/6/4/{Two orientations}}{
 \begin{scope}[shift={(\xx,0)}]
 \fill[sea!16] (0,0) rectangle (\w,\h);
 \ifnum\xx=10 \fill[rust!22] (0,4) rectangle (1,5);
 \draw[rust,thick] (.16,4.16)--(.84,4.84) (.16,4.84)--(.84,4.16);\fi
 \draw[step=1,sea!65,thin] (0,0) grid (\w,\h);
 \draw[sea!90!black] (0,0) rectangle (\w,\h);
 \node[below,font=\small] at (\w/2,-.26){\name};
 \end{scope}}
\end{tikzpicture}

\caption{ At $k=5$ the maximum area is 25. To obtain 24 at the same perimeter, remove a corner or take a $4$ by $6$ rectangle in either orientation. Thus $h_1=4+2=6$. The same count holds for every $k\ge2$.}
\end{figure}
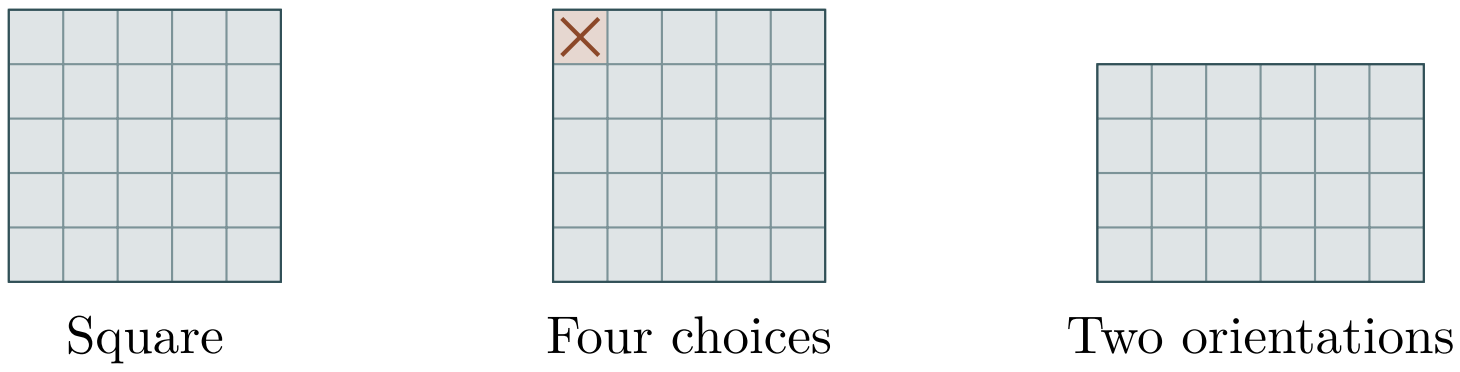

The first six entries of the stable sequence are $1,6,22,68,187,470$. In particular, the operator in \eqref{eq:counter} acts on $Q^{k^2-1}V^{2k}$ with multiplier $(-4)(-3)=12$. The second coefficient rules out that particular equation.

In fact no band of fixed width can give the same test. Given $J\ge0$, retain only terms $Q^{d_n-j}V^n$ with $0\le j\le J$ and $d_n\ge j$. Whatever their coefficients, the resulting series is annihilated by
\[
 \prod_{j=0}^J (4\theta-\delta^2+4j)(4\theta-\delta^2+4j+1).
\]
Indeed, one of the two factors at offset $j$ vanishes according to the parity of $n$. The leading-term example in \cite[Appendix B.3]{li} is the case $J=0$. It still satisfies the degree hypothesis of \cite[Lemma~3.7]{li} and hence obeys no algebraic ordinary differential equation in $V$ over $\C(Q,V)$. This is why the growing width matters.

\smallskip\noindent\textit{Comparison with the square lattice.}
For $0\le j<k$, our result and \cite[Eq.~(33)]{lt} give
\[
 [Q^{k^2-j}]A_{2k}(Q)=[z^{k^2-j}]L_{2k}(z)=h_j,
\]
where $L_{2k}$ is the square-lattice coefficient of Luo and Tian. A planar minus-spin set has $2(q+r)$ boundary edges in its plane and $2|S|$ broken longitudinal bonds in the cubic lattice. Its cubic weight is therefore $Q^{|S|}V^{|\partial S|/2}$, where $\partial S$ denotes the planar edge boundary. The longitudinal variable plays the role of the planar field fugacity. The same four-corner construction appears in \cite[proof of Lemma~3.6]{po}. The two pressures differ, as Appendix~\ref{sec:comparison} shows.

The same method also applies to the planar problem. The planar series $\Phi$ defined in Appendix~\ref{sec:comparison} satisfies the same degree bound by the planar area inequality and the product estimate above. By \cite[Eq.~(33)]{lt} it has the same stable sequence. Propositions~\ref{prop:force} and~\ref{prop:notrec} therefore also give independence of its mixed derivatives in the two formal variables. Here the field fugacity must remain a variable.

\section{A differential relation would force a recurrence}

Call a sequence $(h_j)_{j\ge0}$ polynomially recurrent if there are polynomials $p_0,\ldots,p_D\in\C[X]$, not all zero, with
\begin{equation}
 \sum_{d=0}^D p_d(j)h_{j+d}=0\qquad(j\ge0).
 \label{eq:rec}
\end{equation}
We adapt the truncation argument of \cite[Lemma 3.7]{li}. The new step is to keep the distance $j$ from the maximal degree as a second variable. This prevents a cancellation such as \eqref{eq:counter}.

\begin{prop}\label{prop:force}
Let $G\in\C[Q][[V]]$ satisfy $\deg_Q[V^n]G\le n^2/4$. For every fixed $j\ge0$ suppose $[V^{2k}Q^{k^2-j}]G=h_j$ for all sufficiently large $k$. If the mixed derivatives of $G$ are algebraically dependent over $\C(Q,V)$, then \eqref{eq:rec} holds.
\end{prop}

\begin{proof}
\emph{Linearization.}
Choose a finite rectangle of indices containing a dependent family. Put $U_{ab}=\theta^a\delta^bG$. In each variable the change from ordinary to Euler derivatives is triangular, with diagonal $Q^a$ or $V^b$. Thus the $U_{ab}$ in this rectangle are dependent over $\C(Q,V)$.

Clear denominators and choose a nonzero relation $P(Q,V,U)=0$ with $P\in\C[Q,V][X_{ab}]$ of minimal total degree in $X$. This degree is positive because $\C[Q,V]$ embeds into the series ring. In characteristic zero at least one $P_{X_{ab}}$ is a nonzero polynomial. If it vanished at $U$, it would give a relation of smaller degree. Thus the gradient at $U$ is nonzero. Let $s$ be the least $V$-order of the nonzero evaluations and set
\[
 A_{ab}(Q)=[V^s]P_{X_{ab}}(Q,V,U).
\]
At least one $A_{ab}$ is nonzero. Split $U=W+T$, where $W$ retains degrees below $2k$ in $V$. Taylor expansion of $P(Q,V,U-T)$ about $U$ gives
\[
 P(Q,V,W)\equiv-\sum_{a,b}P_{X_{ab}}(Q,V,U)T_{ab}
 \pmod {V^{4k}} .
\]
The term of degree zero in $T$ vanishes by the relation, and every term of degree at least two in $T$ has order at least $4k$. At order $2k+s<4k$ only degree $s$ in the first factor and degree $2k$ in the second can contribute. Thus
\begin{equation}
 [V^{2k+s}]P(Q,V,W)=-\sum_{a,b} A_{ab}(Q)[V^{2k}]U_{ab}.
 \label{eq:linear}
\end{equation}

\emph{Degree bound for the truncated polynomial.}
Let $C$ bound the $Q$-degrees of all coefficients of $P$. A monomial with coefficient $Q^\ell V^r$ contributes products of coefficients of $W$ at orders $n_i$ satisfying
\[
 0\le n_i\le M=2k-1,\qquad
 \sum_i n_i=2k+s-r\le M+s+1 .
\]
Euler differentiation preserves monomial exponents. The $Q$-degree of this product including its coefficient is at most $C+\tfrac14\sum_i n_i^2$. Take $k$ large enough that $M>s+1$. If $0<a\le b<M$ are two entries, replacing them by $a-1,b+1$ increases the sum of squares by $2(b-a)+2$. Repeating leaves at most one entry strictly between $0$ and $M$, and at most one entry equal to $M$. Thus the degree on the left of \eqref{eq:linear} is at most
\[
 C+\frac{M^2+(s+1)^2}{4}
 = k^2-k+C+\frac{1+(s+1)^2}{4}.
\]
For fixed $j$ this is less than $k^2-j$ as soon as $k>j+C+(1+(s+1)^2)/4$. The bound does not depend on the number of factors.

\emph{A nonzero recurrence.}
Write $A_{ab}(Q)=\sum_{d=0}^D c_{abd}Q^d$ with a common bound $D$. Fix $j$ first. Take $k$ beyond the degree bound and all stability thresholds for $j,\ldots,j+D$, with $k^2>j+D$. Put $m=k^2-j-d$. Then
\[
 [Q^m V^{2k}]U_{ab}=m^a(2k)^b[Q^m V^{2k}]G
                    =m^a(2k)^b h_{j+d}.
\]
Extracting $Q^{k^2-j}$ on the right of \eqref{eq:linear} and using stability at the finitely many offsets $j+d$ gives
\begin{equation}
 \sum_d R_d(k,j)h_{j+d}=0,\qquad
 R_d(v,X)=\sum_{a,b}c_{abd}(v^2-X-d)^a(2v)^b .
 \label{eq:poly}
\end{equation}
For each fixed $j$, the polynomial $\sum_d R_d(v,j)h_{j+d}$ vanishes at all sufficiently large integers $v=k$. It is therefore identically zero in $\C[v]$. No uniform threshold in $j$ is required.

Choose $d$ with some $c_{abd}\ne0$. The substitution $(v,X)\mapsto(v^2-X-d,2v)$ has inverse $(x,y)\mapsto(y/2,y^2/4-x-d)$. Thus $R_d$ is nonzero. Set $M_*=\max_{R_d\ne0}\deg_v R_d$ and define
\[
 p_d(X)=[v^{M_*}]R_d(v,X).
\]
Thus some $p_d$ is nonzero. Taking this coefficient for every $j$ gives \eqref{eq:rec}.
\end{proof}

\section{Why the counts exclude differential relations}

\begin{prop}\label{prop:notrec}
Neither the four-partition counts $b_j$ of \eqref{eq:parts} nor the stable coefficients $h_j$ of \eqref{eq:band} satisfy a recurrence of the form \eqref{eq:rec}.
\end{prop}
\begin{proof}
Let $H$ now denote either generating function. Both are analytic for $|z|<1$ by local uniform convergence of the product and the theta series. For $0<t<1$ and every positive integer $M$,
\[
 H(t)\ge\prod_{m=1}^M(1-t^m)^{-4}\ge(M!)^{-4}(1-t)^{-4M}.
\]
Hence the radius of convergence is one. No rational function can have this growth at one. Since the coefficients are integers, the P\'olya--Carlson theorem \cite{carl} gives a natural boundary on the unit circle.

A recurrence would instead give a linear differential equation \cite{stan}.
Write $\mathcal D=z\,d/dz$. Multiply \eqref{eq:rec} by $z^{j+D}$ and sum over $j\ge0$. For a function $H$ with these coefficients this gives
\[
 \sum_{d=0}^D z^{D-d}p_d(\mathcal D-d)H=B(z),
\]
where $B$ is a polynomial from the initial terms. If $s=\max_d\deg p_d$, the coefficient of the highest ordinary derivative is
\[
 z^s\sum_{d=0}^D z^{D-d}[X^s]p_d(X),
\]
which is nonzero since the powers are distinct. The equation permits continuation through every point of the circle except possibly the finitely many zeros of this coefficient. For $s=0$ it gives a rational function directly. Both conclusions are impossible.
\end{proof}

\begin{proof}[Proof of Theorem~\ref{thm:main}]
Theorem~\ref{thm:band} supplies the degree bound and the same stable sequence for $F$ and $\exp F$. Proposition~\ref{prop:force} would give a recurrence for that sequence from a relation for either function. Proposition~\ref{prop:notrec} rules it out.
\end{proof}

\subsection{Separating the two transverse directions}\label{sec:three}
When the two transverse couplings differ, put $Y=\e^{-4K_z}$ and $Z=\e^{-4K_y}$, following the order $x,z,y$ of the run counts. The two run counts now specify a rectangle, so the sum over its possible shapes disappears. The difficulty is that several terms of the linearized equation may have the same total order. We isolate one by varying the difference between the side lengths.

Retain the two transverse run counts separately. Let $F_3$ be the coefficientwise reduced pressure with weights $Q^pY^qZ^r$. We work in the fraction field of $\C[Q][[Y,Z]]$.
\begin{theorem}\label{thm:three}
For each of $G=F_3$ and $G=\exp F_3$ separately, all mixed partial derivatives in $Q,Y,Z$, including $G$ itself, are algebraically independent over $\C(Q,Y,Z)$.
\end{theorem}
\begin{proof}
The exchange in Lemma~\ref{lem:box} preserves each directional count. Truncating by total degree in $Y,Z$ therefore gives the coefficientwise limit. The $Q$-degree at $(q,r)$ is at most $qr$ by Lemma~\ref{lem:flat} and superadditivity of the product on nonnegative pairs. For any split into two nonempty groups of orders $(a,b)$ and $(q-a,r-b)$, the loss is
\[
 a(r-b)+b(q-a)\ge (a+r-b-1)+(b+q-a-1)=q+r-2.
\]
All four entries are positive. This applies both to distinct slices and to products in the logarithm or exponential. Lemma~\ref{lem:corners} gives, for $q,r\ge2$,
\[
 [Q^{qr-j}Y^qZ^r]G=b_j\qquad(0\le j<\min(q,r)).
\]
Here $b_j$ is the four-partition count in \eqref{eq:parts}. There is no sum over aspect ratios.

Use Euler derivatives $U_{abc}=(Q\partial_Q)^a(Y\partial_Y)^b(Z\partial_Z)^c G$. As in Proposition~\ref{prop:force}, a relation would give a polynomial $P$ of minimal degree in the derivative variables, with some nonzero evaluated gradient. Let $s$ be the least total transverse degree in the entire gradient. Among its terms at degree $s$ choose $Y^\alpha Z^\beta$ with largest $\alpha$. Bound the $Q$-degrees in this layer by $D$ and those of the coefficients of $P$ by $C_0$.

Fix $j\ge0$, then an integer $g>D+j$. Put $q=r+g$, $N=q+r$ and let $r$ grow. Truncate the derivatives to total transverse degree below $N$, obtaining $W$. Expand $P(W)$ at $U$ and extract
\[
 [Q^{qr-j}Y^{q+\alpha}Z^{r+\beta}].
\]
The Taylor remainder has order at least $2N>N+s$. By minimality of $s$, only the gradient layer $s$ times the tail layer $N$ can contribute. Each factor of transverse order $t$ has degree at most $t^2/4$ since $qr\le(q+r)^2/4$. With $M=N-1>s+1$ the same sum of squares estimate as in Proposition~\ref{prop:force} bounds the degree on the truncated side by
\[
 C_0+\tfrac14((N-1)^2+(s+1)^2)
 =qr+C_0+\tfrac14(g^2-2N+1+(s+1)^2)<qr-j
\]
for all sufficiently large $r$ at fixed $j,g$. By the choice of $\alpha$ across all gradient components, every other position is $(\alpha-e,\beta+e)$ with $e\ge1$. It needs a tail at $(q+e,r-e)$. For $r>\alpha$ the degree of their product is at most
\[
 D+(q+e)(r-e)=D+qr-eg-e^2<qr-j.
\]
Only the selected position remains. Write $c_{abcd}=[Q^dY^\alpha Z^\beta]P_{X_{abc}}(U)$. For $r>j+D$ the stable coefficients give
\[
 \sum_{d=0}^D R_d(q,r,j)b_{j+d}=0,\qquad
 R_d(q,r,X)=\sum_{a,b,c}c_{abcd}(qr-X-d)^a q^b r^c.
\]
For each fixed $j,g$ this is an identity in $r$ on substituting $q=r+g$. Each coefficient then vanishes for infinitely many $g$. Thus it is an identity in $q,r$ for each $j$. No uniform threshold in $g$ is needed.

The substitution $(q,r,X)\mapsto(qr-X-d,q,r)$ has polynomial inverse $(x,y,z)\mapsto(y,z,yz-x-d)$. Some $R_d$ is therefore nonzero. Choose a monomial $q^u r^v$ whose coefficient in one such $R_d$ is a nonzero polynomial in $X$. Comparing this coefficient in the identity gives a nontrivial polynomial recurrence for $b_j$. This contradicts Proposition~\ref{prop:notrec}.
\end{proof}

Specializing $Y=Z$ combines the separate coefficients. Theorem~\ref{thm:three} alone does not imply Theorem~\ref{thm:main}, and neither theorem settles the isotropic case.

\subsection{Which relations remain between the two families?}\label{sec:joint}
Let $F_*$ denote $F$ or $F_3$ and let $K$ be the corresponding rational function field. Write $L$ for the field over $K$ generated by all derivatives of $F_*$, including order zero. We claim that $T=\exp F_*$ is transcendental over $L$. Thus one can add $T$ to the entire family of pressure derivatives. Every higher derivative of $T$ is already a polynomial in this enlarged family by the chain rule.

To prove the claim, set $D=\partial_Q$. If $T$ were algebraic, choose its monic minimal polynomial $\sum_{i=0}^n c_i X^i$ over $L$. We have $c_0\ne0$. Differentiate the relation at $T$ and subtract $n(DF_*)$ times the relation. Since $DT=TDF_*$, the result has degree below $n$ and every coefficient vanishes. In particular,
\[
 Dc_0/c_0=nDF_* .
\]
By Theorems~\ref{thm:main} and~\ref{thm:three}, $c_0$ is a rational function of finitely many independent derivatives. Suppose the highest order present is $m\ge1$. Each derivative of order $m$ gives a distinct derivative of order $m+1$ under $D$. None occurs on the right. Comparing coefficients shows that $c_0$ has zero partial derivative with respect to each variable of order $m$. In characteristic zero this removes that order. Repeating gives $c_0=f(F_*)$ with $f\in K(X)^\times$. Comparing the coefficient of $DF_*$ now gives $f'(X)/f(X)=n$. This is impossible since a rational logarithmic derivative tends to zero at infinity.

\section{From the series to thermodynamic functions}

Theorem~\ref{thm:main} concerns formal power series. To obtain a statement about equilibrium observables we need control of the finite-volume logarithms. Li et al.\ \cite[Theorem~3.1]{li} proved local uniform convergence for $|Q|,|V|<\e^{-24}$. We give a direct bound that also controls the finite differences in Lemma~\ref{lem:box}.

Put $R=1/400$, $C=135/8192$ and $\rho=\max(|Q|,|V|)/R$. Apply the three forward differences to the unnormalized box logarithm and write
\[
 T_m=(\Delta_1\Delta_2\Delta_3\log\Xi)(m,m,m).
\]
Appendix~\ref{sec:boxes} proves that the reduced pressure is holomorphic for $\rho<1$ and that
\begin{equation}\label{eq:err}
 |F-T_m|\le C\rho^{2m+5}\qquad(m\ge0).
\end{equation}
The exponent is sharp. The first omitted terms come from the three straight segments of length $m+2$. The bound is sufficient for convergence and makes no prediction about the critical point. The box size must grow with the desired accuracy.

After clearing denominators, an identity of germs anywhere in this bidisk extends to the origin. Its Taylor series would contradict Theorem~\ref{thm:main}. This gives the same independence for analytic germs.

\subsection{Two families of bonds}
For $0<Q,V<R$ the all-plus state contributes $(N+1)N^2$ satisfied bonds in each direction. Restoring its weight and dividing the log by $N^3$ gives in the limit
\[
 {\mathcal P}=K_x+2K_\perp+F .
\]
Let $B_x$ denote the sum of spin products over longitudinal bonds in a finite cube, and let $B_\perp$ denote the corresponding sum over both transverse directions. Differentiating the logarithm of the partition function gives the mean bond products per site
\begin{align}
 \dd_{K_x}{\mathcal P}&=1-4\theta F, &
 \dd_{K_\perp}{\mathcal P}&=2-4\delta F. \label{eq:response}
\end{align}
Differentiating once more gives
\[
 \dd_{K_x}\dd_{K_\perp}\mathcal P=16\theta\delta F
 =\lim_{N\to\infty}N^{-3}\operatorname{Cov}(B_x,B_\perp).
\]
The logarithm generates the higher joint cumulants in the same way. Local uniform convergence on a complex neighborhood justifies the limits of derivatives by the Cauchy integral formula.

\subsection{Including the physical couplings}

Work at a point of the polydisk with $QV\ne0$. Choose local logarithms, so that $K_x=-\tfrac14\log Q$ and $K_\perp=-\tfrac14\log V$. Put $E=\C(Q,V,K_x,K_\perp)$.

\begin{cor}\label{cor:responses}
For each of ${\mathcal P}$ and $\exp {\mathcal P}$ separately, all distinct mixed derivatives in $K_x,K_\perp$, including order zero, are algebraically independent over $E$ as germs.
\end{cor}

\begin{proof}
First take $G=F$ or $\exp F$. Its derivatives in $Q,V$ are single-valued throughout the polydisk. Clear denominators in a putative relation over $E$ and write it as a polynomial in $K_x,K_\perp$ with coefficients polynomial in $Q,V$ and these derivatives. Continue around each coordinate axis independently. The coefficients return unchanged, while the arguments of the polynomial become
\[
 (K_x-\tfrac{\pi i}2 m,\ K_\perp-\tfrac{\pi i}2 n),\qquad (m,n)\in\Z^2 .
\]
A polynomial vanishing on this grid is zero, by applying the one-variable assertion twice. This holds at every nearby point. Each coefficient thus vanishes as a germ, contrary to Theorem~\ref{thm:main} for any nonzero coefficient polynomial.

The change to coupling derivatives is triangular on each finite rectangle of orders, with diagonal entries $(-4Q)^i(-4V)^j$. Adding $K_x+2K_\perp$ to $F$ translates these derivatives by elements of $E$. For $\exp F$ we multiply by $Q^{-1/4}V^{-1/2}$. Adjoining this factor is an algebraic extension and preserves algebraic independence. The product rule gives another invertible triangular change over that extension.
\end{proof}

\section{What the mean bond sums tell us about fluctuations}

\subsection{Analytic and algebraic dependence}
We return to the response $\chi_{x\perp}$ introduced in Section~1. By Corollary~\ref{cor:responses},
\[
 \dd_{K_x}\dd_{K_\perp}{\mathcal P}
 \quad\text{is transcendental over}\quad
 E(u_x,u_\perp).
\]
An algebraic relation would give a polynomial identity among three distinct derivatives after we clear denominators. This conclusion concerns functions of two couplings. It says nothing about the arithmetic nature of a single measured value.

Can we nevertheless use the two means as coordinates? The first two terms of the expansion suffice to answer this question locally. A single flipped spin gives $QV^2$. A pair of neighboring spins in the same layer gives $Q^2V^3$ in each of two orientations. Hence $F=QV^2+2Q^2V^3+O(V^4)$. A monomial $Q^aV^b$ contributes a rank-one matrix proportional to $(a,b)^{\mathsf T}(a,b)$ to the Hessian. The vectors $(1,2)$ and $(2,3)$ have determinant $-1$. Thus
\[
 \det\nabla^2_{K_x,K_\perp}\mathcal P
 =16^2\cdot 2Q^3V^5+O_Q(V^6).
\]
For fixed $0<Q<R$ and sufficiently small $V>0$, this determinant is positive. It is the Jacobian of $(K_x,K_\perp)\mapsto(u_x,u_\perp)$. The inverse function theorem now gives $\chi_{x\perp}$ as an analytic function of the means near each such point. No algebraic function can give this response on the same neighborhood.

We can also count the independent responses up to any given order. Let $L_n$ be the field over $E$ generated by all derivatives of ${\mathcal P}$ of orders $1$ through $n$. Then
\[
 \operatorname{trdeg}_{E} L_n=\sum_{s=1}^n(s+1)=\frac{n(n+3)}2.
\]
At order $n$, the $n+1$ distinct joint cumulants per site thus add $n+1$ to the transcendence degree. In particular, even if we include the two variances per site among the known quantities, the covariance satisfies no algebraic relation over the resulting field.

\subsection{The role of anisotropy}
The distinction between independent and equal couplings is already visible in the first derivatives. At $K_x=K_\perp$, cubic symmetry gives $u_\perp=2u_x$ because there are two directions within each layer. Thus a relation that is impossible on an open set holds identically on the diagonal.

The same loss of information occurs in the series. Setting $Q=V=t$ gives
\[
 [t^n]F(t,t)=\sum_{m=2}^{n}[Q^{n-m}]A_m(Q).
\]
This sum mixes the planar terms used in our proof with contributions from many layers. The deficit $j$ that distinguished the mixed derivatives is no longer available. Whether the isotropic pressure satisfies an algebraic differential equation remains open.

\clearpage\appendix
\section{Where the cubic and square-lattice series first differ}\label{sec:comparison}

The four-corner formula gives $k$ coefficients at order $2k$. For $k\ge3$ the two physical expansions agree beyond this range. We give a direct comparison that does not require counting partitions.

For a square of side $N$ let
\[
 Y_N(Q,V)=\sum_{T\subseteq[1,N]^2} Q^{|T|} V^{|\partial T|/2},\qquad
 \Phi=\lim_{N\to\infty} N^{-2}\log Y_N .
\]
The boundary includes edges to the fixed exterior. The limit exists coefficientwise by the two-axis version of Lemma~\ref{lem:box}. Indeed, for either cut, every occupied line costs at least one run parallel to it, and a nonempty set has at least one run perpendicular to it. The same exchange gives affinity in both side lengths. This is the reduced square-lattice series with field fugacity $Q$ and half-perimeter variable $V$.

Write $d_t=\lfloor t^2/4\rfloor$, $L_t=[V^t]\Phi$ and $\Delta_n=[V^n](F-\Phi)$. Here $\Delta_n$ denotes a coefficient difference. Set $B_n=1+d_{n-2}$.

\begin{prop}\label{prop:compare}
For $n\ge4$, $\deg_Q\Delta_n=B_n$. Its leading coefficient is $-1$ for $n=4$ and
\[
 -2d_{n-2}(1+\mathbf{1}_{\{n\ {\rm odd}\}})\qquad(n\ge5).
\]
In particular, at order $2k$ the two pressures agree for deficits $0\le j<2k-2$ from degree $k^2$ and differ at $j=2k-2$.
\end{prop}

\begin{proof}
Compare $\Xi_{[1,N]^3}$ with $Y_N^N$ on the same minus sets. Let $e_x(S)$ count longitudinal bonds with both ends in $S$. The two weights are
\[
 Q^{|S|-e_x(S)}V^n,\qquad Q^{|S|}V^n .
\]
Their difference requires overlapping projections in two adjacent planes. Write $\mathcal D=\Xi_{[1,N]^3}-Y_N^N$. If the occupied slices have half-perimeters $n_i$, each slice has half-perimeter at least two and area at most $d_{n_i}$. Since $d_t-d_{t-1}=\lfloor t/2\rfloor$, moving one unit from a smaller part to a larger one never decreases the area bound. Merging parts also increases the bound. Two or more slices therefore give at most $B_n$ sites. Three or more give at most $M_n=2+d_{n-4}$.

Put $U=Y_N^N-1$. In $\log(1+U+\mathcal D)-\log(1+U)$ every product contains $\mathcal D$. If it has order $a\ge4$ and the remaining factors have total order $n-a\ge2$, the degree is at most
\[
 1+d_{a-2}+d_{n-a}\le M_n<B_n .
\]
For $n=4,5$ there is no such product. For $n\ge6$, two slices each of order at least three reach at most $2+d_{n-3}<B_n$.

Only a singleton next to a balanced full rectangle can attain $B_n$. The site projects onto any of the $d_{n-2}$ sites. The rectangle has two orientations for odd $n$ and one otherwise. Each fixed arrangement has asymptotically one placement per site. Both slice orders count unless $n=4$, when the two sites are indistinguishable. The leading sign is negative since only the independent planes retain the top power. In fact $\Delta_4=Q-Q^2$.
\end{proof}

\subsection{The next corrections}
For $n\ge6$ put $t=n-3$, $R_n=2+d_t$ and
\[
 E_n=(2-\mathbf{1}_{\{n=6\}})(1+\mathbf{1}_{\{t\ {\rm odd}\}})(2d_t+t)
        +9\mathbf{1}_{\{n=8\}} .
\]
\begin{prop}\label{prop:next}
The polynomial $\Delta_n-2(1-Q)\theta L_{n-2}$ has degree $R_n$ and leading coefficient $-E_n$.
\end{prop}
\begin{proof}
For two slices with one singleton, every occupied site of the other slice offers one overlap. At finite $N$ their total contribution to $[V^n]\mathcal D$ is
\[
 2(N-1)(1-Q)\theta[V^{n-2}]Y_N .
\]
Replacing $Y_N$ here by $\log Y_N$ changes only degrees at most $1+1+d_{n-4}=M_n<R_n$. Indeed every correction contains at least two positive orders summing to $n-2$. Thus we may replace the sum by its logarithm before dividing by $N^3$ and taking the limit. This yields the term subtracted in the proposition through degree $R_n$. The preceding proof also excludes three slices and nonlinear logarithm terms at these degrees.

Among pairs of nonsingleton slices, the split $3+t$ attains $R_n$ with a domino and a balanced $a$ by $b$ rectangle, where $a+b=t$ and $ab=d_t$. For a fixed rectangle the two domino directions give $(a+1)b+a(b+1)=2d_t+t$ overlapping positions. Each contributes $-1$ at the top degree, even if both sites overlap. There are two rectangle orientations when $t$ is odd. For $n=6$ both shapes are dominoes, so we fix the lower one as the rectangle and count only one slice order.

If both orders are at least four, the bound is $4+d_{n-4}$. It reaches $R_n$ only at $n=8$. Two filled $2$ by $2$ squares then overlap in nine relative positions. This accounts for the last term in $E_n$.
\end{proof}

For $n=2k$ set $m=k-1\ge2$, $D=m^2+1$ and $h_{-1}=0$. Since $D-R_{2k}=m-1$, the planar count in \eqref{eq:band} and Proposition~\ref{prop:next} give $k-1$ consecutive terms:
\[
 [Q^{D-j}]\Delta_{2k}
 =2\big((m^2-j+1)h_{j-1}-(m^2-j)h_j\big)
 -\mathbf{1}_{\{j=m-1\}}E_{2k},\qquad 0\le j<m .
\]
At $n=6$ the first two coefficients are $-8,-42$. At $n=8$ the first three are $-18,-78,-289$. The endpoint deductions are $14$ and $68+9$, respectively.

\subsection{Where the four-corner count fails}
\begin{prop}\label{prop:boundary}
For $k\ge3$ and $G=F,\Phi,\exp F$ or $\exp\Phi$,
\[
 [Q^{k^2-k}V^{2k}]G=h_k-8k-4 .
\]
\end{prop}
\begin{proof}
The degree $k^2-k$ exceeds $B_{2k}$. Products of two or more nonconstant factors also have degree at most $B_{2k}$, since the smallest positive order is two. Thus it suffices to count planar sets. Write $q=k+s$, $r=k-s$. The missing area is $u=k-s^2$. For $|s|\ge2$ and $u\ge0$, Lemma~\ref{lem:corners} still applies. For $s=0,\pm1$ we have $u=\min(q,r)$.

There must be $q$ occupied rows and $r$ occupied columns. Suppose one row were missing. Equality would require $u=r$, $q\ge r$ and a full Cartesian product of $q-1$ rows and $r$ columns. All rows would have identical runs, forcing $q-1$ to divide $q$, impossible since $q\ge3$. The column argument is the same. Each occupied line therefore contains a single interval. A gap in a projection would split the rows and columns into two nonempty groups of sizes $(a,b)$ and $(c,d)$ with at least $ad+bc\ge2k-2>u$ missing cells.

When a full row and column exist, use Lemma~\ref{lem:corners}. If no row is full, each misses exactly one end cell and $q\le r$. Since a row misses just one end cell, it meets exactly one of the two outer columns. These columns are nonempty complementary intervals. They split the rows into a top and a bottom block, so each missing cell has a unique corner. The case of no full column follows by symmetry.

Conversely, the corner diagrams cannot overlap at this budget. Meeting from opposite sides requires their combined extent to exceed the side length. The only failure is deletion of an entire shortest side. Deleting an interior line would require extra cells between it and a parallel side. Each shortest side of length $u$ can be deleted in $u+1$ ways, according to the split between its two corners. The square loses $4(k+1)$ choices. Each of the other two rectangles loses $2k$. This gives the stated subtraction.
\end{proof}

For example, at order $V^6$ the four-corner prediction at $Q^6$ is $68$, but both pressures give $40$. The first difference occurs at $Q^5$, where the cubic and planar coefficients are $35$ and $43$.

\clearpage\section{An error bound for the eight-box difference}\label{sec:boxes}
Use $R,C,\rho$ from Section~7. Let $F_N=N^{-3}\log\Xi_{[1,N]^3}$ and define
\[
 \|G\|_R=\sum_{a,b\ge0}|[Q^aV^b]G|R^{a+b}.
\]
\begin{prop}\label{prop:boxbound}
For $N\ge1$ and $m\ge0$,
\[
 \|F_N\|_R+\|F-F_N\|_R\le C,\qquad
 \|T_m\|_R+\|F-T_m\|_R\le C .
\]
Both approximations converge to $F$ in this norm and hence uniformly on the closed bidisk. For $0<\rho<1$,
\[
 |F-F_N|\le \frac{3C}{N}\max_{s\ge1}s\rho^s .
\]
The first nonzero homogeneous part of $F-T_m$ is $QV^{2L}+2Q^LV^{L+1}$, where $L=m+2$. For $h=i+j$ and $0<\rho<1$,
\[
 |\partial_{K_x}^i\partial_{K_\perp}^j(F-T_m)|
 \le C\,4^h\max_{s\in\mathbb N,\ s\ge2m+5}s^h\rho^s .
\]
\end{prop}
\begin{proof}
\emph{Contours.}
We give a direct convergence proof. For general criteria see \cite{kp,fp,ue}. Call two lattice edges adjacent if they share an elementary square. The set of broken bonds meets each square in an even number of edges. So does each of its connected components, which we call contours. Conversely any finite edge set with this parity determines spins uniquely from the exterior plus state. Interchanging two successive steps along different axes preserves crossing parity, and backtracking cancels. Thus every closed path crosses the set an even number of times.

Let $I_\gamma$ be the minus set recovered from a single contour. A rectangular box admits exactly the contours for which $I_\gamma$ lies inside it. Indeed all contour edges must meet the box and the exterior is connected. The partition sum is the sum over families of contours with no two sharing an edge or a square. Nesting is allowed. If the directional edge counts of $\gamma$ are $m_i$, each is even and at least two. Its weight is $Q^{m_x/2}V^{(m_y+m_z)/2}$.

First assign a separate variable $z_\gamma$ to each contour and give it norm $20^{-s}$ for $s=|\gamma|$. Use the sum of absolute coefficients weighted multiplicatively by these norms. This norm is submultiplicative and dominates the norm after substitution, since $R=20^{-2}$.

\emph{A rooted estimate.}
At most $4s$ edges outside a contour are adjacent to it. On each square it meets there are at most as many outside edges as contour edges, and each edge lies on four squares. Fix an edge $e$ and declare it open. Open all other edges independently with probability $p=1/6$ on the finite set of candidate edges and their neighbors. For $\gamma\ni e$ the event that its edges are exactly the open component of $e$ has probability at least $p^{s-1}(1-p)^{4s}$. The events are disjoint. With $u=3/50$ we have $u/(p(1-p)^4)<3/4$, so
\[
 \sum_{\gamma\ni e}u^{|\gamma|}\le p(3/4)^6=243/8192 .
\]

\emph{Insertion.}
Let $Z$ be the sum over a finite candidate list. Adding a candidate $\gamma$ changes its logarithm by
\[
 \log\!\big(1+z_\gamma\exp(\log Z_0-\log Z)\big),
\]
where $Z_0$ omits all candidates conflicting with $\gamma$. By induction on the enlarged list size, each earlier insertion of $\eta$ costs at most $(10/9)u^{|\eta|}$ in norm. This holds for the first insertion by the logarithm series. Delete conflicting candidates one at a time. Each touches one of at most $5s$ edges in or adjacent to $\gamma$. Thus
\[
 \|\log Z_0-\log Z\|\le5s(10/9)(243/8192)=675s/4096<s\log(6/5).
\]
The increment inside the logarithm has norm at most $20^{-s}(6/5)^s=u^s<1/10$. The logarithm series proves the induction. Summing over $3(N+1)N^2$ root edges counts each contour at least six times. The resulting upper bound per site is
\[
 \frac36(1+1/N)\frac{10}{9}\frac{243}{8192}=C(1+1/N).
\]
The logarithm series converges absolutely on the closed bidisk. Its exponential equals the finite partition sum there by the formal identity and continuity. This proves nonvanishing and fixes the branch by its value zero at the origin. Lemma~\ref{lem:box} gives coefficientwise limits. On any smaller bidisk of radius $\rho R$ the tail from total degree $d$ has norm at most $2C\rho^d$. This proves local uniform convergence.

\emph{Translations.}
A monomial in the contour logarithm has the same coefficient when we remove every unused candidate. It vanishes if its distinct contours split into two noninteracting groups, by factorization. For each surviving monomial use the bounding box of $\bigcup_\gamma I_\gamma$ with side lengths $d_i$. This union records admissibility of every factor even for nested or repeated contours. It need not equal the minus set of the combined configuration.

A translation class has $\prod_i(l_i-d_i+1)_+$ placements in a box of lengths $l_i$. At any fixed total degree only finitely many classes occur, since the edges form a connected set of bounded size in a graph of finite degree. For any finite list of classes take the limit of the absolute norm bound on cubes. Each normalized placement count tends to one. Taking the supremum over finite lists bounds the total weight by $C$. 

The three forward differences retain precisely the classes with each $d_i\le m+1$. The remaining classes give $F-T_m$. For cubes the normalized multiplicity is $w_N=\prod_i(1-(d_i-1)/N)_+$. Both $w_N$ and the indicator for the three differences lie in $[0,1]$ and tend to one for each class. Splitting the absolute weight of each class between the approximation and its remainder proves both joint bounds. Dominated convergence gives convergence in norm.

For a class of total degree $s$ there are $2s$ boundary edges counted with multiplicity. Each of the $d_i$ lattice layers perpendicular to axis $i$ meets some individual interior. Indeed, if an intermediate layer were empty, every boundary edge would touch an interior site strictly on one side or the other. No elementary square can contain sites on both strict sides. This would disconnect the edge set. In each occupied layer, a nonempty finite slice of one interior has at least two boundary edges in each transverse direction. Thus $4d_i\le 2s$. It follows that $1-w_N\le\sum_i(d_i-1)/N\le3s/N$. Multiplication by $\rho^s$ and summation give the finite-size bound.

\emph{First missing degree.}
To locate the first missing degree we return to the same box logarithms before taking differences. Give each flipped site its own variable. At fixed degree the finite sums agree after all site variables are set to one. We do not identify individual site products with contour products. The monomials of the logarithm with disconnected site support vanish by factorization. For a surviving product let $d_i$ now be the bounding lengths of its site support. A projection onto two axes is connected. Its spanning tree needs at least $d_j-1$ edges in one direction and $d_k-1$ in the other. Each projected point requires at least one run. Thus a monomial $Q^aV^b$ satisfies
\[
 a\ge d_y+d_z-1,\qquad b\ge2d_x+d_y+d_z-2 .
\]
The same translation count applies. An omitted product has some $d_i\ge L$, hence $a+b\ge2L+1$. Equality requires a straight segment of length $L$. Two nonempty factors would already give two runs along that segment. Only a single factor contributes, with coefficient one per orientation. The three weights give the stated homogeneous part. Finally, differentiation multiplies each coefficient by $(-4a)^i(-4b)^j$. The norm bound and the missing degrees give the estimate.
\end{proof}

\clearpage
\section*{Use of artificial intelligence and formal verification}

\noindent\textit{Use of AI.}
We used AI assistants, including OpenAI Codex, in developing the mathematical arguments and writing this paper. The assistants proposed proof strategies, derived intermediate results, checked arguments for gaps, and helped write the Lean proofs. We also used them to search the literature, compute finite-volume examples, and draft and revise the manuscript. The authors take responsibility for the manuscript and for the correspondence between the formal statements and the physical model.

\smallskip
\noindent\textit{Scope of the Lean proofs.}
The Lean~4.37.1 proofs start from finite spin sums with plus boundary conditions. They establish Theorems~\ref{thm:main} and~\ref{thm:three} separately for the reduced pressure and its exponential. They include the stable coefficients of Theorem~\ref{thm:band}, the recurrence argument of Proposition~\ref{prop:force} in Euler derivatives, and the two nonrecurrence results of Proposition~\ref{prop:notrec}. The formal proofs of Proposition~\ref{prop:notrec} use radial growth at roots of unity. The three-variable proof encodes $Y^q Z^r$ as $U^q V^{q+r}$. A separate Lean check establishes the joint independence result in Section~\ref{sec:joint}.

The formalization also covers the coefficient comparisons in Propositions~\ref{prop:compare}--\ref{prop:boundary} and the norm, convergence, and error estimates in Proposition~\ref{prop:boxbound}. Lean checks the formal statements. The identification of the physical observables, the passage to coupling derivatives in Corollary~\ref{cor:responses}, and the interpretation of bond fluctuations in Section~8 rely on the arguments in the text.

\smallskip
\noindent\textit{Code availability.}
The Lean source files are currently in a private repository.


{\small
\begin{thebibliography}{99}
\setlength{\itemsep}{6pt}
\bibitem{ising} E. Ising. Beitrag zur Theorie des Ferromagnetismus. \emph{Z. Phys.} \href{https://doi.org/10.1007/BF02980577}{\textbf{31} (1925), 253--258}.
\bibitem{kw} H. A. Kramers and G. H. Wannier. Statistics of the two-dimensional ferromagnet. Part I. \emph{Phys. Rev.} \href{https://doi.org/10.1103/PhysRev.60.252}{\textbf{60} (1941), 252--262}.
\bibitem{ons} L. Onsager. Crystal statistics. I. A two-dimensional model with an order-disorder transition. \emph{Phys. Rev.} \href{https://doi.org/10.1103/PhysRev.65.117}{\textbf{65} (1944), 117--149}.
\bibitem{kauf} B. Kaufman. Crystal statistics. II. Partition function evaluated by spinor analysis. \emph{Phys. Rev.} \href{https://doi.org/10.1103/PhysRev.76.1232}{\textbf{76} (1949), 1232--1243}.
\bibitem{kac} M. Kac and J. C. Ward. A combinatorial solution of the two-dimensional Ising model. \emph{Phys. Rev.} \href{https://doi.org/10.1103/PhysRev.88.1332}{\textbf{88} (1952), 1332--1337}.
\bibitem{mcc} B. M. McCoy and J. M. Maillard. \href{https://doi.org/10.1143/PTP.127.791}{The importance of the Ising model}. \emph{Prog. Theor. Phys.} \textbf{127} (2012), 791--817.
\bibitem{vis} G. M. Viswanathan, M. A. G. Portillo, E. P. Raposo and M. G. E. da Luz. \href{https://doi.org/10.3390/e24111665}{What does it take to solve the 3D Ising model? Minimal necessary conditions for a valid solution}. \emph{Entropy} \textbf{24} (2022), 1665.
\bibitem{li} J. Li, Y. Li, Y. Qi and H.-Y. Sun.
\emph{Differential transcendence and non-holonomicity of the three-dimensional Ising model}.
\href{https://arxiv.org/abs/2612.02396v1}{arXiv:2612.02396v1} (2026), Sections 3 and 5.2, Appendix B.
\bibitem{arith} J. Li, Y. Li, Y. Qi and H.-Y. Sun. \emph{An exact solution to the three-dimensional Ising model: the arithmetic construction}. \href{https://arxiv.org/abs/2612.31314v1}{arXiv:2612.31314v1} (2026).
\bibitem{ves} M. E. Fisher, A. J. Guttmann and S. G. Whittington. \href{https://doi.org/10.1088/0305-4470/24/13/023}{Two-dimensional lattice vesicles and polygons}. \emph{J. Phys. A} \textbf{24} (1991), 3095--3106.
\bibitem{po} T. Prellberg and A. L. Owczarek.
\href{https://doi.org/10.1007/s002200050565}{On the asymptotics of the finite-perimeter partition function of two-dimensional lattice vesicles}.
\emph{Commun. Math. Phys.} \textbf{201} (1999), 493--505.
\bibitem{meissner} K. A. Meissner, D. Ircha, W. Olszewski, J. Ruta and A. S{\l}apek.
\href{https://doi.org/10.1007/s10955-023-03161-z}{Ising model with a magnetic field}. \emph{J. Stat. Phys.} \textbf{190} (2023), 152.
\bibitem{lt} R. Luo and J. Tian. \emph{Galois conjugation, droplet growth, and the differential transcendence of the Ising model in nonzero field}. \href{https://arxiv.org/abs/2611.08033v1}{arXiv:2611.08033v1} (2026).
\bibitem{hansel} D. Hansel, J. M. Maillard, J. Oitmaa and M. J. Velgakis. Analytical properties of the anisotropic cubic Ising model. \emph{J. Stat. Phys.} \href{https://doi.org/10.1007/BF01010400}{\textbf{48} (1987), 69--80}.
\bibitem{ge} A. J. Guttmann and I. G. Enting. Solvability of some statistical mechanical systems. \emph{Phys. Rev. Lett.} \href{https://doi.org/10.1103/PhysRevLett.76.344}{\textbf{76} (1996), 344--347}.
\bibitem{gut} A. J. Guttmann. Indicators of solvability for lattice models. \emph{Discrete Math.} \href{https://doi.org/10.1016/S0012-365X(99)00262-9}{\textbf{217} (2000), 167--189}.
\bibitem{rech} A. Rechnitzer. Haruspicy and anisotropic generating functions. \emph{Adv. Appl. Math.} \href{https://doi.org/10.1016/S0196-8858(02)00534-1}{\textbf{30} (2003), 228--257}.
\bibitem{rech2} A. Rechnitzer. \href{https://doi.org/10.1016/j.jcta.2005.04.010}{Haruspicy 2: The anisotropic generating function of self-avoiding polygons is not D-finite}. \emph{J. Combin. Theory Ser. A} \textbf{113} (2006), 520--546.
\bibitem{tu} Z. C. Tu. Cyclotomic resonances and generic non-D-finiteness of the three-dimensional Ising model. \href{https://arxiv.org/abs/2611.37518}{arXiv:2611.37518} (2026).
\bibitem{lip} L. Lipshitz. D-finite power series. \emph{J. Algebra} \href{https://doi.org/10.1016/0021-8693(89)90222-6}{\textbf{122} (1989), 353--373}.
\bibitem{rub} L. A. Rubel. \href{https://doi.org/10.1080/00029890.1989.11972282}{A survey of transcendentally transcendental functions}. \emph{Amer. Math. Monthly} \textbf{96} (1989), 777--788.
\bibitem{sus} A. J. Guttmann, I. Jensen, J.-M. Maillard and J. Pantone. \href{https://doi.org/10.1088/1751-8113/49/50/504002}{Is the full susceptibility of the square-lattice Ising model a differentially algebraic function?} \emph{J. Phys. A} \textbf{49} (2016), 504002.
\bibitem{lt0} R. Luo and J. Tian. Droplets obstruct Onsager-type solutions of the Ising model in a magnetic field. \href{https://arxiv.org/abs/2610.20569}{arXiv:2610.20569} (2026).
\bibitem{sy} M. F. Sykes, J. W. Essam and D. S. Gaunt. Derivation of low-temperature expansions for the Ising model of a ferromagnet and an antiferromagnet. \emph{J. Math. Phys.} \href{https://doi.org/10.1063/1.1704279}{\textbf{6} (1965), 283--298}.
\bibitem{sy2} M. F. Sykes, D. S. Gaunt, J. W. Essam and C. J. Elliott. Derivation of low-temperature expansions for Ising model. VI. Three-dimensional lattices-temperature grouping. \emph{J. Phys. A} \href{https://doi.org/10.1088/0305-4470/6/10/009}{\textbf{6} (1973), 1507--1516}.
\bibitem{ent} I. G. Enting. Some algebraic techniques for obtaining low-temperature series expansions. \emph{Aust. J. Phys.} \href{https://doi.org/10.1071/PH780515}{\textbf{31} (1978), 515--522}.
\bibitem{at} H. Arisue and K. Tabata. \href{https://doi.org/10.1016/0920-5632(95)00367-I}{Low-temperature series for Ising model by finite-lattice method}. \emph{Nucl. Phys. B Proc. Suppl.} \textbf{42} (1995), 740--742.
\bibitem{bha} G. Bhanot, M. Creutz and J. Lacki. \href{https://doi.org/10.1103/PhysRevLett.69.1841}{Low temperature expansion for the Ising model}. \emph{Phys. Rev. Lett.} \textbf{69} (1992), 1841--1844.
\bibitem{ge2} A. J. Guttmann and I. G. Enting. \href{https://doi.org/10.1088/0305-4470/26/4/010}{Series studies of the Potts model. I. The simple cubic Ising model}. \emph{J. Phys. A} \textbf{26} (1993), 807--821.
\bibitem{stan} R. P. Stanley. \href{https://doi.org/10.1016/S0195-6698(80)80051-5}{Differentiably finite power series}. \emph{Eur. J. Combin.} \textbf{1} (1980), 175--188.
\bibitem{carl} F. Carlson. \"Uber Potenzreihen mit ganzzahligen Koeffizienten. \emph{Math. Z.} \href{https://doi.org/10.1007/BF01378331}{\textbf{9} (1921), 1--13}.
\bibitem{kp} R. Koteck\'y and D. Preiss. Cluster expansion for abstract polymer models. \emph{Commun. Math. Phys.} \href{https://doi.org/10.1007/BF01211762}{\textbf{103} (1986), 491--498}.
\bibitem{fp} R. Fern\'andez and A. Procacci. \href{https://doi.org/10.1007/s00220-007-0279-2}{Cluster expansion for abstract polymer models. New bounds from an old approach}. \emph{Commun. Math. Phys.} \textbf{274} (2007), 123--140.
\bibitem{ue} D. Ueltschi. \href{https://doi.org/10.17323/1609-4514-2004-4-2-511-522}{Cluster expansions and correlation functions}. \emph{Mosc. Math. J.} \textbf{4} (2004), 511--522.
\end{thebibliography}}
\end{document}